\documentclass[12pt]{article}
\usepackage{amsfonts,amssymb,epsfig,amsmath,mathtools,xcolor}
\usepackage{color}

\usepackage{mathtools}
\usepackage{amssymb}
\usepackage{mathrsfs}
\usepackage{graphicx}
\usepackage{subcaption}
\usepackage{hyperref}

\renewcommand{\baselinestretch}{1.2}

\DeclareMathOperator{\Tr}{Tr}

\usepackage{graphicx}
\usepackage{epstopdf}
\usepackage{amsmath, amssymb}
\usepackage{comment}
\allowdisplaybreaks

\usepackage{subcaption}
\usepackage{float}
\usepackage{cellspace}
\usepackage{longtable,makecell}
\usepackage{tabularx}
\usepackage{ytableau}
\usepackage[vcentermath]{youngtab}

\usepackage{tablefootnote}
\usepackage{hyphenat}
\ytableausetup{smalltableaux, aligntableaux = center}

\usepackage{multirow}

\newcommand{\be}{\begin{eqnarray}}
\newcommand{\ee}{\end{eqnarray}}

\newcommand{\bn}{\begin{enumerate}}
\newcommand{\en}{\end{enumerate}}

\begin{document}

\makeatletter \@addtoreset{equation}{section} \makeatother
\renewcommand{\theequation}{\thesection.\arabic{equation}}
\renewcommand{\thefootnote}{\alph{footnote}}

\begin{titlepage}

\begin{center}
\hfill 
\\

\vspace{2cm}

{\Large\bf Binary black hole cohomologies}

\vspace{2cm}

\renewcommand{\thefootnote}{\alph{footnote}}

{\large Seok Kim 
and Jiyoo Park
}

\vspace{0.7cm}

\textit{
Department of Physics and Astronomy \& Center for
Theoretical Physics,\\
Seoul National University, Seoul 08826, Korea.}

\vspace{0.7cm}

E-mails: {\tt  seokkimseok@gmail.com, pjy3873@snu.ac.kr}

\end{center}

\vspace{0.1cm}

\begin{abstract}

We study binary cohomologies of the form $O_1\partial^J O_2$ in $\mathcal{N}=4$ Yang-Mills
theory, where both $O_{1,2}$ are cohomologies, perturbatively in $g_{\rm YM}$. 
Although trace relations may trivialize it
for heavy $O_{1,2}$, it was conjectured to exist for large enough $J$ by large separation
of $O_{1,2}$ in the AdS dual. We study this conjecture 
in the $SU(2)$ theory. When $O_1$ is the lightest black hole  
state and $O_2$ is a supergraviton of spin $S$,
the product is nontrivial for $J+S\geq 2$ and provides gray galaxy 
microstates. When both $O_{1,2}$ are the lightest black hole 
state, the product is nontrivial for $J\geq 7$, which we interpret as the 
$N=2$ version of binary black hole states.

\end{abstract}

\end{titlepage}

\renewcommand{\thefootnote}{\arabic{footnote}}

\setcounter{footnote}{0}

\renewcommand{\baselinestretch}{1}

\tableofcontents

\renewcommand{\baselinestretch}{1.2}

\section{Introduction and summary}

We will study a class of supercharge cohomologies 
\cite{Grant:2008sk,Chang:2013fba} in $\mathcal{N}=4$ Yang-Mills theory, 
hoping to shed more lights on the BPS black hole states in $AdS_5\times S^5$. 
For the recent developments in this program, see \cite{Chang:2022mjp,Choi:2022caq} 
and references thereof. Various structures have been observed about these cohomologies.
First, it was suggested to distinguish the black hole and multi-graviton cohomologies 
by the fortuity criterion \cite{Chang:2024zqi}, i.e. whether 
trace relations of matrices play roles to make them $Q$-closed.
Within the black hole type, further classifications are made depending 
on whether it is a core black hole state or 
dressed by matters such as gravitons or 
D-branes. Different dressed cohomologies are suggested as
the microstates of various dressed AdS black holes:  
products of black hole and graviton cohomologies \cite{Choi:2023znd} as 
BPS gray galaxies \cite{Kim:2023sig,Bajaj:2024utv,Choi:2025lck}; 
brane-fused cohomologies \cite{deMelloKoch:2024pcs,Kim:2026mch,deMelloKoch:2026sbd} 
as the dual giant dressed black holes \cite{Choi:2024xnv,Jones:2025gno}; 
baryon-fused cohomologies \cite{Choi:2026faq}
as black holes dressed by baryonic condensates \cite{Klebanov:2007us,Amariti:2016mnz}. 
See also \cite{Kibe:2026qid,deMelloKoch:2026cvn} for studies on cohomologies 
with dressed structures.

Partly inspired by these developments, we study the binary cohomologies 
represented by
\begin{equation}\label{product-general}
  O_1\partial^J O_2\ ,
\end{equation}
where $O_1$ and $O_2$ respectively represent cohomologies and 
$\partial$ denotes a BPS derivative.
In the AdS$_5$ gravity dual, this is a binary object 
in which the conformal descendant $\partial^J O_2$ is 
displaced away from the center of global AdS and orbits around $O_1$. 
There are three cases of (\ref{product-general}):
\begin{enumerate}

\item Both $O_{1,2}$ are gravitons; 

\item $O_1$ is a black hole state and $O_2$ is a graviton; 

\item Both are black hole states. 

\end{enumerate}
The case 1 yields multi-graviton states if unlifted by trace relations. 
The case 2 would be gray galaxy microstates. We interpret case 3 as the microstates 
of yet unconstructed BPS binary black holes.\footnote{
The cohomologies of \cite{deMelloKoch:2026cvn} appear to have a 
novel binary structure different from (\ref{product-general}).} 
If $J$ is large, the anomalous dimension of  
(\ref{product-general}) is argued to be small, power-law suppressed in 
$\frac{1}{J}\ll 1$ \cite{Alday:2007mf,Komargodski:2012ek}. 
However, to see if it remains exactly BPS, 
one should check if the anomalous dimension is exactly zero. We shall study 
this problem in the cases 2 and 3, perturbatively   
in the weak Yang-Mills coupling constant $g_{\rm YM}^2$.

In case 1, two graviton cohomologies can be multiplied  
unless they are heavy giant gravitons, not particularly related to the values of $J$. 
The graviton Fock space admits the product of two graviton
wavefunctions to form `2-particle' BPS states. However, there do not seem to be 
similar notions for black hole states. 
In particular, for not so large $J$, the products in the case 2 are often 
shown to be trivial. This was interpreted as forbidden BPS gray galaxy hairs if the 
graviton wavefunctions are not supported well away from the 
horizon \cite{Choi:2023znd}. 
In this sense, the minimal allowed $J$ would be probing the 
size of the black hole. The case 3 is more intriguing, 
as the minimal $J$ probes the size of one black hole by 
another. In both cases, we observe with several choices of $O_{1,2}$'s that 
there are minimal $J$ above which (\ref{product-general}) remains BPS.

In Section 2, we study the binary cohomologies in the $SU(2)$ theory. 
Although this theory is at the opposite extreme of the large $N$ 
holography, we hope the simple examples here to disclose universal structures.
We will always choose the black hole cohomologies 
to be the lightest one in the $SU(2)$ theory, which we call 
$O_0$: see (\ref{core}). We choose 
$O_1=O_2=O_0$ for case 3, while $O_1=O_0$ and $O_2$ a graviton 
for case 2. In the former case, (\ref{product-general}) is 
nontrivial for $J\geq 7$. When the graviton $O_2$ in case 2 carries 
spin $S$, (\ref{product-general}) is nontrivial for $J+S\geq 2$. 
As we shall elaborate in Section 2, the proof of these results 
crucially uses the properties of the operator $O_0$. 
It will be interesting to have a general argument for the existence of 
the lower bound on $J$. Note that \cite{deMelloKoch:2024pcs} provides a general 
argument that (\ref{product-general}) is a nontrivial cohomology for infinitely many
$J$'s, which is along the lines of our conjecture but weaker than it.

In Section 3, we revisit the index of the $SU(2)$ cohomologies. 
\cite{Choi:2023znd} studied the 
$SU(2)$ index subtracted by that of the graviton cohomologies till certain 
order, and attempted to interpret it with possible  gray galaxy
cohomologies. With our results in 
Section 2.1, we make a more solid study on their contributions to the index. 
In particular, although those listed in Section 2.1 are all nontrivial for $J+S\geq 2$, 
some of them are cohomologous to the superconformal descendants of lower 
ones, either at classical or 1-loop level. Understanding this is important 
for the precise interpretation of the index. 
One may regard some of these descendant relations as inherited from those of the 
supergraviton relations, but in general the presence of $O_0$ obstructs such inheritance. 
For large enough $J$, we expect that all the gray galaxy 
cohomologies of Section 2.1 are independent. It will be interesting to 
find the threshold $J$ for this phenomenon, which we do not systematically 
study in this paper.

\section{Binary cohomologies}\label{sec:Binary_cohomologies}

The $\mathcal{N}=4$ Yang--Mills theory has $16$ Poincare supercharges 
$Q^i_\alpha$, $\bar{Q}_{i\dot\alpha}$ and $16$ conformal supercharges 
$S_{i\alpha}$, $\bar{S}^i_{\dot\alpha}$, where $i=1,\cdots,4$ and $\alpha=\pm$, $\dot\alpha=\dot{\pm}$ are respectively the $SU(4)\sim SO(6)$ R-symmetry 
and the $SO(4)\subset SO(4,2)$ indices. The $\frac{1}{16}$-BPS operators 
are annihilated by $Q\equiv Q^4_-$ and $S\equiv S_4^{-}$. In radial quantization, 
$S_i^\alpha$ is Hermitian conjugate to $Q^i_\alpha$, so we shall sometimes write 
$S=Q^\dag$. The operators annihilated by $Q$ and $Q^\dag$ are also annihilated by 
\begin{equation}\label{BPS-algebra}
  2\{Q,Q^\dag\}=E-(R_1+R_2+R_3+J_1+J_2)\equiv E-E_{\rm BPS}\ , 
\end{equation}
where $E$ is the scaling dimension of the operator, 
$R_{1,2,3}$ and $J_{1,2}$ are respectively the Cartans of $SO(6)$ and $SO(4)$. 
The supercharges are nilpotent, $Q^2=0$ and $(Q^\dag)^2=0$.
So the BPS operators are in 1-to-1 map to the cohomology classes 
of $Q$, which is defined by identifying operators related by 
$Q$-exact shifts. To find a representative of a cohomology class, one should 
find a $Q$-closed operator which is not $Q$-exact.

In $\mathcal{N}=1$ setup, the theory has $1$ vector multiplet and $3$ chiral multiplets, 
in the adjoint representation of the gauge group. 
Among these, the BPS elementary fields are given by
\begin{eqnarray}
  f_{++}&:&\textrm{among the field strength }f_{\alpha\beta}\ ,\ f_{\dot\alpha\dot\beta}\\
  \bar\lambda_{\dot\alpha}&:&\textrm{among the gauginos }
  \lambda_\alpha\ ,\ \bar\lambda_{\dot\alpha}\nonumber\\
  \bar\phi^m&:&\textrm{scalars in the antichiral multiplets}\nonumber\\
  \psi_{m+}&:&\textrm{among the chiralinos } \psi_{m\alpha}
  \textrm{ in the chiral multiplets}
  \nonumber
\end{eqnarray}
where $m=1,2,3$. These fields can be acted by arbitrary numbers of holomorphic covariant
derivatives $D_{+\dot\alpha}=\partial_{+\dot\alpha}-i[A_{+\dot\alpha},\ \ ]$ 
to form all possible BPS letters, with the constraint that all $\dot\alpha$ indices
appearing in a letter are symmetrized to avoid redundancies from 
$[D_{+\dot\alpha},D_{+\dot\beta}]=f_{++}\epsilon_{\dot{\alpha}\dot{\beta}}$ and 
$D_{+\dot\alpha}\bar\lambda^{\dot\alpha}=[\bar\phi^m,\psi_m]$. 
(We use the convention $\epsilon^{\dot+\dot-}=-\epsilon_{\dot+\dot-}=+1$, 
$X^{\dot\alpha}\equiv\epsilon^{\dot\alpha\dot\beta}X_{\dot\beta}$.) 
Below, we shall write these BPS 
fields and derivatives as  
\begin{equation}
  f\ ,\ \lambda_{\dot\alpha}\ ,\ \phi^m\ ,\ \psi_m\ ,\ D_{\dot\alpha}\ .
\end{equation}
In $SU(N)$ theory, the letters are all $N\times N$ traceless matrices.
We are interested in the gauge-invariant polynomials of these letters 
which are $Q$-closed but not $Q$-exact. In particular, we shall discuss this problem 
in the perturbation series in the Yang-Mills coupling $g_{\rm YM}$.

Normalizing the elementary fields such that their kinetic terms have 
the factor of $g_{\rm YM}^{-2}$ in front, the quantum supercharge $Q$ admits 
the following perturbative expansion in $g_{\rm YM}^2$,
\begin{align}\label{Q-pert}
    Q = \sum_{n=0}^{\infty}g_{\rm YM}^{2n} Q_n\ ,
\end{align}
where the operators $Q_n$ are independent of $g_{\rm YM}$. 
The leading term $Q_0$ defines the classical supercharge, for the classical 
interacting field theory. Its actions on the BPS elementary fields and derivatives 
are given by 
\begin{eqnarray}\label{classical-Q}
  &&[Q_0,\phi^m] =0\ \ ,\ \ 
  \{Q_0,\psi_m\}=-i\epsilon_{mnp}[\phi^n,\phi^p]\,, \\
  &&\{Q_0,\lambda_{\dot\alpha}\} =0\ \ ,\ \ [Q_0,f]=i[\phi^m,\psi_m]\ \ ,\ \ 
  [Q_0,D_{\dot\alpha}] = -i[\lambda_{\dot\alpha},\ \ \}\ .\nonumber
\end{eqnarray}
The quantum corrections $Q_n$ with $n>0$ are studied in \cite{Budzik:2025zvu,Li:2026eub}.
$Q_n$ are called the $n$-loop supercharge, and $Q_0$ the tree level supercharge.

By introducing auxiliary coordinates $(z^{\dot\alpha},\theta_n)$, one can 
express $Q_n$ in rather compact forms. Here, $\theta_n$ are anticommuting variables. 
We introduce the superfield $C(z,\theta)$ \cite{Chang:2013fba}  
\begin{align}\label{eq:superfield}
    C(z,\theta)= -i\left(\lambda(z) + 2\theta_n\phi^n (z) + \epsilon^{mnp}\theta_m\theta_n \psi_p(z)+4\theta_1\theta_2\theta_3f(z) \right)
\end{align}
for the BPS letters, where
\begin{eqnarray}
    &&\phi^m (z) = \sum_{n=0}^{\infty} \frac{1}{n!}(z^{\dot\alpha}D_{\dot\alpha})^n \phi^m\,,  \quad \psi_m (z) = \sum_{n=0}^{\infty} \frac{1}{n!}(z^{\dot\alpha}D_{\dot\alpha})^n \psi_m\,, \nonumber\\
    &&\lambda(z) = \sum_{n=0}^{\infty} \frac{1}{(n+1)!}(z^{\dot\alpha}D_{\dot\alpha})^n (z^{\dot\beta} \lambda_{\dot\beta})\,, \quad f(z) = \sum_{n=0}^{\infty} \frac{1}{n!}(z^{\dot\alpha}D_{\dot\alpha})^n f\,.
\end{eqnarray}
In terms of this superfield, the action of the tree level supercharge $Q_0$ is given by 
\begin{align}
    Q_0C(z,\theta) = \frac{1}{2}[C(z,\theta),C(z,\theta)] \ .
\end{align}
The action of the 1-loop supercharge $Q_1$ is given by \cite{Budzik:2025zvu}
\begin{eqnarray}
  \hspace*{-1cm}  
  &&Q_1(C^A(z,\theta)\partial_{\dot+}^m\partial_{\dot-}^nC^B(z,\theta')) 
    = -\kappa^2 f_{ACD}f_{BCE}(\theta_1-\theta'_1)(\theta_2-\theta'_2)(\theta_3-\theta'_3)\frac{1}{m+n+2}\\
  \hspace*{-2cm}&&\hspace{4cm}
    \sum_{k=0}^m\sum_{l=0}^n\frac{1}{k+l+1}\binom{m}{k}\binom{n}{l}(\partial_{\dot+}^k\partial_{\dot-}^l\partial_{\dot\alpha}C^D(z,\theta))(\partial_{\dot+}^{m-k}\partial_{\dot-}^{n-l}\partial^{\dot\alpha}C^E(z,\theta'))
    \nonumber
\end{eqnarray}
where $\kappa$ is the dual Coxeter number of the gauge group and $f_{ABC}$ are the structure constants. Here $\partial_{\dot{\pm}}$ refer to the derivatives 
with the auxiliary $z^{\dot{\alpha}}$ variables. 
For the cases where both superfields contain derivatives, 
the $Q_1$ action can be obtained by using
\begin{align}
\partial_{\dot\alpha}Q_1(fg)=Q_1((\partial_{\dot\alpha}f)g)+Q_1(f(\partial_{\dot\alpha}g))
\end{align}
repeatedly. The expressions for higher $Q_n$ are given 
by eqn.(2.11) of \cite{Li:2026eub}. $Q_n$ annihilates $n+1$ 
and creates two letters/superfields. 
The two superfields created are dressed by at least $n$ pairs of 
contracted $z^{\dot\alpha}$ derivatives, 
\begin{equation}\label{Qn-structure}
    (\partial_{\dot\alpha_1}\cdots\partial_{\dot\alpha_n}C^A(z,\theta))(\partial^{\dot\alpha_1}\cdots\partial^{\dot\alpha_n}C^B(z,\theta))\ ,
\end{equation}
implying that the two created letters have the corresponding 
$\dot\alpha$ indices.

Among the generators of the superconformal algebra $PSU(2,2|4)$, those which commute with $Q\equiv Q^4_-$ and $Q^\dag$ form a $PSU(1,2|3)$ subalgebra.
Cohomologies form representations of $PSU(1,2|3)$. This fact will be useful in 
the studies of this paper. 
The actions of the classical fermionic generators of $PSU(1,2|3)$ on 
the superfield \eqref{eq:superfield} are given by \cite{Budzik:2025zvu}
\begin{eqnarray}
    &&Q^m_+ C(z,\theta) =\partial_{\theta_m}C(z,\theta)\ \ ,\ \ 
    \quad S^+_m C(z,\theta) = \theta_m(z^{\dot\alpha}\partial_{\dot\alpha} 
    + \theta_n \partial_{\theta_n})C(z,\theta)\,,\nonumber \\
    &&\bar{Q}_{m\dot\alpha}C(z,\theta) =\theta_m\partial_{\dot\alpha}C(z,\theta)
    \ \ ,\ \ \bar{S}^{m\dot\alpha} C(z,\theta) = 
    z^{\dot\alpha}\partial_{\theta_m}C(z,\theta) \,.
\end{eqnarray}
Using the $z^{\dot\alpha}$-dependent `component' fields, one obtains
\begin{alignat}{3}\label{commuting-Q-S}
    Q^m_+ &:\quad
        &\partial_{\dot\alpha}\lambda(z) &\mapsto 2\partial_{\dot\alpha}\phi^m(z)\,,
        &\qquad \phi^n(z) &\mapsto -\epsilon^{mnp}\psi_p(z)\,, \nonumber\\
    &
        & \psi_n(z) &\mapsto 2\delta^m_n f(z)\,,
        &\qquad f(z) &\mapsto 0\,, \nonumber\\
    S_m^+ &:\quad
        & \lambda(z) &\mapsto 0\,,
        &\qquad \phi^n(z) &\mapsto -\frac{1}{2}\delta^n_m z^{\dot\alpha}\partial_{\dot\alpha}\lambda(z)\,, \nonumber\\
    &
        & \psi_n(z) &\mapsto -\epsilon_{mnp}(1+z^{\dot\alpha}\partial_{\dot\alpha})\phi^p(z)\,,
        &\qquad f(z) &\mapsto -\left(1+\frac{1}{2}z^{\dot\alpha}\partial_{\dot\alpha}\right)\psi_m(z)\,, \nonumber\\
    \bar Q_{m\dot\alpha} &:\quad
        & \lambda(z) &\mapsto 0\,,
        &\qquad \phi^n(z) &\mapsto -\frac{1}{2}\delta^n _m\partial_{\dot\alpha}\lambda(z)\,, \nonumber\\
    &
        & \psi_n(z) &\mapsto -\epsilon_{mnp}\partial_{\dot\alpha}\phi^p(z)\,,
        &\qquad f(z) &\mapsto -\frac{1}{2}\partial_{\dot\alpha}\psi_m(z)\,, \nonumber\\
    \bar S^{m\dot\alpha} &:\quad
        & \lambda(z) &\mapsto 2z^{\dot\alpha}\phi^m(z)\,,
        &\qquad \phi^n(z) &\mapsto -z^{\dot\alpha}\epsilon^{mnp}\psi_p(z)\,, \nonumber\\
    &
        & \psi_n(z) &\mapsto 2z^{\dot\alpha}\delta^m_n f(z)\,,
        &\qquad f(z) &\mapsto 0\ .
\end{alignat}

We now explain the general computational scheme of studying the 
perturbative quantum cohomologies. Suppose we are given a classical cohomology class 
represented by $\mathcal{O}_0$, which satisfies $Q_0\mathcal{O}_0=0$ and is not 
$Q_0$-exact. We try to construct its perturbative quantum completion 
\begin{equation}\label{pert-completion}
  \mathcal{O}=\sum_{n=0}^{n_{\rm max}}(g_{\rm YM}^2)^n\mathcal{O}_n
\end{equation}
which is quantum $Q$-closed, $Q\mathcal{O}=0$. Expanding the last equation, 
one obtains
\begin{equation}\label{closed-n-loop}
  Q_0\mathcal{O}_n+Q_1\mathcal{O}_{n-1}+\cdots+Q_n\mathcal{O}_0=0\ \ \
  (\textrm{for}\ n\geq 0)\ .
\end{equation}
If a solution does not exist at certain $n$, 
then the classical cohomology $\mathcal{O}_0$ fails to have a quantum
completion at $n$-loop. Recall that $Q_n$ reduces the number of letters by $n-1$. 
So if $\mathcal{O}_0$ carries $l$ letters, $\mathcal{O}_n$ should carry 
$l-n$ letters to solve (\ref{closed-n-loop}).
Thus, if the quantum completion $\mathcal{O}$ of $\mathcal{O}_0$ exists, 
it truncates at certain finite order $n_{\rm max}$. 
The completion (\ref{pert-completion}) is of course not unique. 
When certain $\mathcal{O}_n$ solves (\ref{closed-n-loop}), adding any $Q_0$-closed 
operator at the same charge sector will also do so. In other words, 
other quantum completed cohomologies 
$\mathcal{O}^\prime=\sum_{n=0}^{n_{\rm max}^\prime}g_{\rm YM}^{2n}\mathcal{O}_n^\prime$, 
$\mathcal{O}^{\prime\prime}, \cdots$ added at different orders 
to $\mathcal{O}$ parametrize the ambiguities as  
\begin{equation}\label{ambiguity}
  \mathcal{O}+g_{\rm YM}^2\mathcal{O}^\prime
  +g_{\rm YM}^4\mathcal{O}^{\prime\prime}+\cdots \ .
\end{equation}

To represent a nontrivial cohomology, $\mathcal{O}$ should not be $Q$-exact. 
Naively, one should check whether $\mathcal{O}$ 
of (\ref{pert-completion}) is proportional to $Q\Lambda$, where
$\Lambda=\sum_n g_{\rm YM}^{2n}\Lambda_n$. 
(This naive criterion will be corrected to a more useful one below, 
around (\ref{exact-leading}).)
Here note that the series expansion
\begin{equation}
  Q\Lambda=\sum_{n}g_{\rm YM}^{2n}\sum_{k=0}^nQ_k\Lambda_{n-k}
  =Q_0\Lambda_0+g_{\rm YM}^2(Q_0\Lambda_1+Q_1\Lambda_0)+\cdots
\end{equation}
may be zero through $\ell-1$'th order and start yielding nonzero terms from the 
$\ell$-loop. In this case, we study if $\mathcal{O}$ can lift by being $Q$-exact at 
the $\ell$-loop order:
\begin{equation}\label{exact-n-loop}
  \mathcal{O}=\sum_{n}g_{\rm YM}^{2n}\mathcal{O}_n
  \stackrel{?}{=}g_{\rm YM}^{-2\ell}Q\Lambda=
  (Q_0\Lambda_\ell+Q_1\Lambda_{\ell-1}+\cdots+ Q_\ell \Lambda_0)
  +\cdots\ ,
\end{equation}
where $\Lambda_n$'s with $n<\ell$ satisfy
\begin{equation}\label{lower-Lambda}
  \sum_{n=0}^kQ_n\Lambda_{k-n}=0\ \ \ \textrm{for all }\ k=0,1,\cdots,\ell-1\ .
\end{equation}
In (\ref{exact-n-loop}), 
we multiplied the factor of $g_{\rm YM}^{-2\ell}$ by rescaling $\Lambda$ 
to make the right hand side start from $g_{\rm YM}^0$ order, 
and $\cdots$ denote the higher order terms in $g_{\rm YM}^2$. 
So apparently, the leading equations for the $\ell$-loop $Q$-exactness are 
\begin{equation}\label{exact-leading}
  \mathcal{O}_0\stackrel{?}{=}Q_0\Lambda_\ell+Q_1\Lambda_{\ell-1}
  +\cdots + Q_\ell \Lambda_0
\end{equation}
and (\ref{lower-Lambda}). In fact, these are the full 
equations which decide whether the $\ell$-loop quantum lift of $\mathcal{O}$ happens, 
not just the leading equations. That is, if an operator $\mathcal{O}$ starting 
from $\mathcal{O}_0$ becomes $Q$-exact at $\ell$-loop order, it pairs with another
operator and becomes anomalous/non-BPS. Since operators which perturbatively
acquire nonzero anomalous dimensions 
cannot be revived back to the BPS sector by the higher order terms, (\ref{exact-leading}) is the criterion for 
the $Q$-exactness.\footnote{
Even if (\ref{exact-leading}) is satisfied, 
higher order equations of (\ref{exact-n-loop}) may not be met
due to the ambiguities (\ref{ambiguity}). Since we are not interested in the 
$Q$-exact lift of $\mathcal{O}^\prime_0, \mathcal{O}^{\prime\prime}_0, \cdots$, 
these equations are not relevant to us.}

Given the quantum completions $\mathcal{O}^{(1)}$, $\mathcal{O}^{(2)}$ of the 
classical cohomologies $\mathcal{O}^{(1)}_0$, $\mathcal{O}^{(2)}_0$, 
we would like to understand whether the classical product cohomology 
$\mathcal{O}^{(1)}_0\mathcal{O}^{(2)}_0$ also admits a $Q$-closed quantum completion. 
Note that the Leibniz rule of $Q_0$ ensures that 
$\mathcal{O}^{(1)}_0\mathcal{O}^{(2)}_0$ is $Q_0$-closed if the constituents are. 
However, $Q_n$'s for higher $n$ do not satisfy the naive Leibniz rule, so  
$\mathcal{O}^{(1)}\mathcal{O}^{(2)}$ will not be $Q$-closed. 
\cite{Li:2026eub} presented the so-called quantum product, which is a $Q$-closed 
quantum completion of $\mathcal{O}^{(1)}_0\mathcal{O}^{(2)}_0$
given the two quantum cohomologies $\mathcal{O}^{(1)}$, $\mathcal{O}^{(2)}$.
Accepting this completion, one only needs to check its quantum $Q$-exactness.

The constituent classical cohomologies $O_{1,2}$ of the product 
(\ref{product-general}) that we will be interested in are the core black hole cohomology 
$O_0$ of (\ref{core}) and single graviton cohomologies. For these, the perturbative 
completions are reported to exist \cite{Li:2026eub,Kibe:2026gsg}. 
(See also \cite{Kim:2026rnx} for the 1-loop completion of $O_0$.)
Therefore, in the remaining subsections, we shall study the question of 
the $Q$-exactness to see when a product of the form (\ref{product-general}) 
represents a nontrivial quantum cohomology.

\subsection{Gray galaxies}

In this section, we study (\ref{product-general}) 
when $O_1$ and $O_2$ are respectively 
black hole type and graviton type cohomologies. We take 
$O_1$ to be the lightest black hole type cohomology discovered in 
\cite{Chang:2022mjp,Choi:2022caq}. 
Its representative, which we call $O_0$, can be chosen as \cite{Choi:2023znd}
\begin{align}\label{core}
    O_0 = \epsilon^{pqr}\Tr{(\phi^m\psi_p)} \Tr{(\phi^n\psi_q)} \Tr{(\psi_m \psi_n \psi_r)}\,.
\end{align}
We take $O_2$ to be a single-particle graviton cohomology. 
Denoting by $G$ a conformal primary single graviton, 
we consider the dressed cohomology 
\begin{align}\label{product-2-types-der}
    O_0~\partial_{\dot+}^{a}\partial_{\dot-}^{b} G\ .
\end{align}
$O_0$ of (\ref{core}) is a singlet under $SU(2)_r$ that rotates the index $\dot\alpha$. 
Therefore, acting the $SU(2)_r$ raising operators on (\ref{product-2-types-der}) will transform the graviton part to its highest weight state. If $G$ is an $SU(2)_r$ singlet, 
$b=0$ for the highest weight state. If $G$ transforms under $SU(2)_r$, 
the highest weight state may contain $\partial_{\dot{-}}$.
All possible highest weight states of (\ref{product-2-types-der})
are given by
\begin{eqnarray}\label{product-1-type-der}
    &&O_0~\partial_{\dot+}^{J}u^{mn}\ \ ,\ \ 
    O_0~\partial_{\dot+}^{J}{u^m}_{\dot{+}}
    \ \ ,\ \ 
    O_0~\partial_{\dot+}^{J}u
    \ ,\nonumber\\
    &&O_0~\partial_{\dot+}^{J}{v^m}_{ n}\ \ ,\ \ 
    O_0~\partial_{\dot+}^{J}v_{m\dot{+}}
    \ ,\nonumber\\
    &&O_0~ \partial_{\dot+}^{J}w^{m}\ \ ,\ \  
    O_0~\partial_{\dot+}^{J}w_{\dot{+}}
\end{eqnarray}
and 
\begin{equation}\label{product-1-type-der-2}
  O_0~\partial_{\dot+}^{J-1}\partial^{\dot\alpha}{u^m}_{\dot\alpha}
  \ \ ,\ \ O_0~\partial_{\dot+}^{J-1}\partial^{\dot\alpha}v_{m\dot\alpha}
  \ \ ,\ \ 
  O_0~\partial_{\dot+}^{J-1}\partial^{\dot\alpha}w_{\dot\alpha}
    \ ,
\end{equation}
where the single-trace graviton cohomologies are given by
\begin{eqnarray}\label{gravitons}
    &&u^{mn} = \Tr{(\phi^{m}\phi^{n})}\ \ ,\ \ 
    {u^m}_{\dot\alpha}= {\rm Tr}(\phi^m\lambda_{\dot\alpha})\ \ ,\ \ 
    u={\rm Tr}(\lambda^{\dot\alpha}\lambda_{\dot\alpha})
    \\
    &&{v^m}_{n}= \Tr{(\phi^{m}\psi_{n})}-\frac{1}{3}\delta^m_{\ n}\Tr{(\phi^{p}\psi_{p})}
    \ \ ,\ \ v_{m\dot\alpha}=
    \Tr(\lambda_{\dot\alpha} \psi_m)
    -\epsilon_{mnp}\Tr(\phi^n D_{\dot\alpha}\phi^p)
    \nonumber\\
    &&w^{m} = \Tr{(\phi^{m}f)}-\frac{1}{4}\epsilon^{mnp}\Tr{(\psi_{n}\psi_{p})}
    \ \ ,\ \ w_{\dot\alpha}=
    \Tr(\lambda_{\dot\alpha} f)+\frac{1}{3}\Tr(\phi^m D_{\dot\alpha}\psi_m)
    -\frac{2}{3}\Tr((D_{\dot\alpha}\phi^m) \psi_m)
    \nonumber\ .
\end{eqnarray}
Note that $O_0$ of (\ref{core}) may also be written as 
\begin{equation}
  O_0=\epsilon^{pqr}{v^m}_p{v^n}_q{\rm Tr}(\psi_{(m}\psi_n\psi_{r)})\ .
\end{equation}
The following transformation rules for the gravitons will be useful later:
\begin{equation}\label{Qm-BMN-grav}
  Q^m_+u^{np}=2\epsilon^{mq(n}{v^{p)}}_q 
  \ \ ,\ \ 
  Q^m_+{v^n}_p=2\delta^m_pw^n-\frac{2}{3}\delta^n_p w^m
  \ \ ,\ \ 
  Q^m_+ w^n=0\ .
\end{equation}

As explained above, to check if (\ref{product-1-type-der}) 
or (\ref{product-1-type-der-2}) represent nontrivial quantum cohomologies, 
we only need to discuss whether they are $Q$-exact or not.

We shall first study the possibilities of classical $Q_0$-exactness, (\ref{exact-leading}) 
at $\ell=0$, and discuss the possibilities of $\ell$-loop exactness later. 
For each $G$, we first checked $Q_0$-exactness by a `mod-$p$ method'
(see \cite{Kim:2026rnx}), increasing $J$ from $0$ until we find the first 
non-trivial cohomology at certain $J=J_0$. 
We find that the $3$ operators on the first line of \eqref{product-1-type-der} 
are $Q_0$-exact for $J=0,1$, while nontrivial for $J_0=2$. 
Those on the second line of (\ref{product-1-type-der}) are $Q_0$-exact for $J=0$, 
and non-trivial for $J_0=1$. Those on the third line of (\ref{product-1-type-der}) 
are nontrivial themselves, at $J_0=0$. As for (\ref{product-1-type-der-2}), 
the first, second and third operators exhibit $J_0=2$, $1$ and $1$ 
respectively. 
For each $G$, it will turn out that these values of $J_0$'s provide the threshold value
for nontrivial cohomologies. That is, the sequence of cohomologies will be nontrivial 
for all $J\geq J_0$.

Now we show that, for all $J\geq J_0$ in each case, the operators 
of (\ref{product-1-type-der}), (\ref{product-1-type-der-2}) cannot be $Q_0$-exact. 
To show this, consider the classical fermionic generators ${\bar{S}}^{m\dot+}$, 
${\bar{S}}^{m\dot-}$, $Q^m_+$ of $PSU(1,2|3)$ which anticommute with $Q_0$.
If either $Q^m_+ O$ or 
$\bar S^{m\dot\alpha} O$ is not $Q_0$-exact, $O$ is not $Q_0$-exact either. 
Below, we shall act suitable combinations of ${\bar{S}}^{m\dot\alpha}$ 
and $Q^m_+$ on (\ref{product-1-type-der}), (\ref{product-1-type-der-2}) 
and see that they cannot be $Q_0$-exact 
for $J\geq J_0$, establishing that (\ref{product-1-type-der}) cannot be 
$Q_0$-exact for $J\geq J_0$.

We first consider $O_0 ~ \partial_{\dot+}^Jw^m$. 
Since $Q^m_+ w^n = 0$ from (\ref{Qm-BMN-grav}), one obtains
\begin{align}\label{O0-w-desc}
    Q^1_+Q^2_+Q^3_+(O_0 ~ \partial_{\dot+}^{J}w^{m}) = 
    \left(Q^1_+Q^2_+Q^3_+O_0\right) \partial_{\dot+}^{J}w^{m}
    \equiv -80 P ~ \partial_{\dot+}^{J}w^{m}
\end{align}
where $P$ is given by 
\begin{equation}
    P=-\frac{1}{80}Q^1_+Q^2_+Q^3_+O_0=w^m w^n \Tr(\psi_m\psi_n f)\ .
\end{equation}
$P$ has terms which contain six $\psi$'s and one $f$ 
(from the $\psi^2$ terms in $w^m$'s). Further considering the 
terms in $\partial_{\dot{+}}^Jw^m$ which contain two $\psi$'s, 
$P~\partial_{\dot+}^{J}w^{m}$ has terms containing 8 $\psi$'s, one $f$ 
and $J$ covariant derivatives $D_{\dot+}$ acting on two of the $\psi$'s. 
The image of $Q_0$ cannot contain such terms, since it produces at least one $\phi^m$ 
or $\lambda_{\dot\alpha}$ from (\ref{classical-Q}) which are not contained 
in the terms that we just identified. In other words, the $\psi^8f^1D^J$ terms 
obstruct the $Q_0$-exactness of (\ref{O0-w-desc})
if they do not cancel. We find that such terms never cancel, 
which shows that $O_0~\partial_{\dot+}^{J}w^{m}$ is not $Q_0$-exact 
for all $J\geq J_0=0$.

Next, for $O_0~\partial_{\dot+}^{J}{v^m}_{n}$ with $J\geq J_0=1$, first note that   
\begin{align}
    \bar S^{m\dot+} \partial_{\dot+}^{J}v^n_{\ p}= J\partial_{\dot+}^{J-1}\left(2\delta^m_{\ p} w^n - \frac{2}{3} \delta^n_{\ p} w^m\right)\,.
\end{align}
Since $O_0$ does not have any $\dot\alpha$ indices, $\bar S^{m\dot+}O_0 = 0$ 
from (\ref{commuting-Q-S}), which implies
\begin{align}\label{O0-v-not-exact}
    \bar S^{m\dot+} (O_0~\partial_{\dot+}^{J}v^n_{\ p})= 
    -2J\delta^m_{\ p}O_0~\partial_{\dot+}^{J-1}w^n
    + \frac{2}{3} J\delta^n_{\ p} O_0~\partial_{\dot+}^{J-1}w^m\ .
\end{align}
From our studies in the previous paragraph, the right hand side is not 
$Q_0$-exact if nonzero. 
For every component of $O_0~\partial^J{v^n}_p$, one can choose $m$ such 
that the right hand side is nonzero and thus not $Q_0$-exact, 
establishing that $O_0~\partial_{\dot+}^{J}{v^m}_{n}$ is 
not $Q_0$-exact for all $J\geq J_0=1$.

Similarly, one obtains 
\begin{equation}
  \bar S^{m\dot+} \bar S^{n\dot+} ( O_0~\partial_{\dot+}^{J}u^{pq}) = -4J(J-1) O_0~\partial_{\dot+}^{J-2}\epsilon^{mn(p} w^{q)}
\end{equation}
for $J\geq J_0=2$. We have already argued that the right hand side 
is not $Q_0$-exact, if nonzero. For every $(pq)$, choosing $m,n$ 
to be different from either $p$ or $q$ yields a nonzero 
right hand side which is not $Q_0$-exact, establishing that 
$O_0 \partial_{\dot{+}}^J u^{pq}$ is not $Q_0$-exact for $J\geq J_0=2$.

Then, consider 
\begin{eqnarray}\label{S-action-others}
    \bar S^{m\dot+}\left(O_0 ~ \partial_{\dot+}^{J}{u^m}_{\dot{+}}\right)
        &=& -(J+2)~O_0 ~\partial_{\dot+}^{J}u^{mm}
        \ \ \ \ \ \  (\text{no sum over } m)\,, \\
    \bar S^{m\dot-}\bar S^{m\dot+}\left(O_0 ~\partial_{\dot+}^{J}u\right)
        &=& -4(J+2)~O_0 ~ \partial_{\dot+}^{J}u^{mm}
        \ \ \ \ \ (\text{no sum over } m)\,,\nonumber \\
    \bar S^{m\dot+}\left(O_0 ~ \partial_{\dot+}^{J}
    v_{n\dot{+}}\right)
        &=& -(J+3)~O_0 ~\partial_{\dot+}^{J}{v^m}_{n}
        \ \ \ \ \ \ \ (\text{for}\ m\neq n)\,,\nonumber \\
    \bar S^{m\dot+}\left(O_0 ~ \partial_{\dot+}^{J}w_{\dot{+}}\right) 
    &=& -\frac{2}{3}(J+4)~O_0 ~ \partial_{\dot+}^{J}w^m\ .\nonumber
\end{eqnarray}
We have shown in the previous paragraph that the right hand sides of the 
first/second lines are not $Q_0$-exact for $J\geq 2$, proving that
$O_0~\partial^J{u^m}_{\dot{+}}$  and $O_0~\partial^Ju$ are not so for $J\geq J_0=2$. 
As for the third line, we have shown around (\ref{O0-v-not-exact}) that 
its right hand side is not $Q_0$-exact for $J\geq 1$, proving that 
$O_0~\partial^J v_{n\dot{+}}$ is not for $J\geq J_0=1$. Finally, the last line is 
not $Q_0$ exact for any $J\geq 0$, showing that $O_0 ~\partial^J w_{\dot{+}}$
is not $Q_0$-exact for $J\geq J_0=0$.

Finally, we consider the operators of (\ref{product-1-type-der-2}). 
Acting $\bar{S}^{m\dot{-}}$ on them, one obtains 
\begin{eqnarray}\label{S-action-others-2}
    \bar S^{m\dot-}\left(O_0~\partial_{\dot+}^{J-1}
    \partial^{\dot\alpha}{u^m}_{\dot\alpha}\right) 
    &=& O_0~\partial_{\dot+}^{J}u^{mm}\ \ \ \ (\text{no sum over } m)\ , \\
    \bar S^{m\dot-}\left(O_0~\partial_{\dot+}^{J-1}\partial^{\dot\alpha} 
    v_{n\dot\alpha}\right)
    &=& 2O_0~\partial_{\dot+}^{J}v^m_{\ n}\ \ \ \ (\text{for}\ m\neq n)\ ,\nonumber\\
    \bar S^{m\dot-}\left(O_0~\partial_{\dot+}^{J-1}\partial^{\dot\alpha}w_{\dot\alpha}
    \right)&=& 2\,O_0~\partial_{\dot+}^{J}w^m\ . \nonumber
\end{eqnarray}
Since the right hand sides are not $Q_0$-exact for $J\geq J_0$ with their 
respective $J_0$, we find that they are all not $Q_0$-exact.\footnote{One might think 
the operators studied in the previous four paragraphs are all $PSU(1,2|3)$ descendants,
since they are reduced by $\bar{S}$'s. This is indeed true for some of them, 
as will be studied in Section 3. However, in general, they are linear combinations 
of primaries and descendants.}

Having proved that all of (\ref{product-1-type-der}), (\ref{product-1-type-der-2}) 
are nontrivial $Q_0$ cohomologies above its own threshold $J_0$, 
now we discuss the possibility of their quantum $Q$-exactness. 
If an operator $O$ is not $Q$-exact at $\ell$'th loop order, 
it should have no solutions to (\ref{exact-leading}) and (\ref{lower-Lambda}).
First note from (\ref{Qn-structure}) that the image of $Q_n$ 
contains letters carrying at least $n$ pairs of contracted ($\dot+,\dot-$) indices. 
On the other hand, except for the case with $G=u$, 
the operators in (\ref{product-1-type-der}) do not carry any $\dot{-}$ indices 
at all, implying that they cannot be images of $Q_n$ at $n>0$. 
So if those operators in (\ref{product-1-type-der}) are $Q$-exact at the 
$\ell$-loop level, only the first term of (\ref{exact-leading}) may account for such 
operators. This is $Q_0$-exactness of $O$ which we have ruled out. 
So all of (\ref{product-1-type-der}) except $O_0~\partial_{\dot+}^{J}u$ 
cannot be $Q$-exact at higher loop levels.

As for $O_0~\partial_{\dot+}^{J}u$ 
and those in (\ref{product-1-type-der-2}), they carry one pair of 
$(\dot{+},\dot{-})$ indices so a priori, they may be an image of $Q_1$. 
However, one can show that they are actually not lifted at 1-loop.
Let us denote by $O$ either 
$O_0\partial^Ju$ or one of (\ref{product-1-type-der-2}). 
Suppose it is  lifted at 1-loop. 
Then, from (\ref{exact-leading}), one should have 
\begin{align}
    O= Q_1X+Q_0Y
\end{align}
for certain $Q_0$-closed operator $X$.
Note that $X$ should not carry any $\dot-$ index, so that  
$Q_1X$ has just one pair of ($\dot+,\dot-$) to match the left hand side. 
Then, consider the action of classical $\bar{S}^{m\dot{-}}$ given by 
(\ref{commuting-Q-S}):
\begin{align}
    \bar S^{m\dot-}O= \bar S^{m\dot-}Q_1X + \bar S^{m\dot-}Q_0Y\,.
\end{align}
Let us denote the 1-loop correction to the classical supercharge $\bar S^{m\dot-}$ 
by $(\bar S^{m\dot-})_1$. 
The superconformal algebra at the tree level and the 1-loop level respectively demand
$\{Q_0,\bar{S}^{m\dot{-}}\}=0$ and 
$\{\bar S^{m\dot-},Q_1\}+\{(\bar S^{m\dot-})_1,Q_0\} = 0$. 
Using these, one obtains
\begin{align}
    \bar S^{m\dot-}Q_1X + \bar S^{m\dot-}Q_0Y = -Q_1\bar S^{m\dot-}X - Q_0(\bar S^{m\dot-})_1X-(\bar S^{m\dot-})_1Q_0X-Q_0\bar S^{m\dot-}Y\,.
\end{align}
Since $X$ is $Q_0$ closed and it does not have $\dot-$ index, it should be annihilated 
by $Q_0$ and $\bar S^{m\dot-}$ (from (\ref{commuting-Q-S})) and one obtains
\begin{align}
    \bar S^{m\dot-}Q_1X + \bar S^{m\dot-}Q_0Y = - Q_0((\bar S^{m\dot-})_1X + \bar S^{m\dot-}Y)\,.
\end{align}
The last expression asserts that $\bar S^{m\dot-}O$ is also $Q_0$-exact, which is a contradiction to (\ref{S-action-others-2}) and the second line of (\ref{S-action-others}).

This completes the proof that (\ref{product-1-type-der}), (\ref{product-1-type-der-2}) 
are not $Q$-exact above their respective threshold values of $J_0$.
Note that, since all these cohomologies consist of odd numbers of letters, 
they cannot be $Q_0$-cohomologous to multi-graviton cohomologies in the $SU(2)$ theory 
which carry even numbers of letters. To clarify this, 
recall that the action of $Q_0$ raises 
the number of letters by $1$. If two cohomologous operators $O_{1}$ and
$O_{2}$ carry different numbers $l_1$ and $l_2$ of letters, 
$O_1-O_2=Q_0\Lambda$, the last equation is satisfied separately among the terms carrying
the same numbers of letters. But since $Q_0$ carries definite letter number $1$, 
this demands that $\Lambda$ is also decomposed into 
two terms $\Lambda=\Lambda_1-\Lambda_2$, each carrying $l_1-1$ and $l_2-1$ letters, such that $O_{1,2}=Q_0\Lambda_{1,2}$ separately. 
Since this is not the case for our black hole and graviton cohomologies, 
they cannot be $Q_0$-cohomologous.
Even at the quantum level, one can generalize this to argue that two cohomologies whose 
leading classical terms carry different numbers of letters cannot be $Q$-cohomologous 
at higher loop order. To see this, let us define the `weight' of an operator
by the sum of the number of letters and the power of $g_{\rm YM}^2$ carried by 
it. The $Q$ of (\ref{Q-pert}) raises the weight by $1$, so one can 
choose a quantum completed cohomology to carry a definite weight. 
If two quantum operators are cohomologous, $g_{\rm YM}^{2\ell}
(\mathcal{O}_1-\mathcal{O}_2)=Q\Lambda$ 
through $\ell$ loop orders, it should again be satisfied among the terms with definite 
weights. Since $Q$ carries weight $1$, $\Lambda$ should decompose into two terms 
such that $\mathcal{O}_{1,2}$ should be separately $Q$-exact, which is not the 
case here. Therefore, the gray galaxy type cohomologies we identified 
cannot be cohomologous to gravitons.

However, (\ref{product-1-type-der}), 
(\ref{product-1-type-der-2}) may not be independent cohomologies among themselves. 
More precisely, a dressed cohomology in (\ref{product-1-type-der}), 
(\ref{product-1-type-der-2}) may be cohomologous to a $PSU(1,2|3)$ descendant of a 
lower dressed cohomology. Many such cases will be found in Section 3. 
Such relations within this class may happen either classically 
or at the 1-loop level.

Some examples in this subsection are already studied at the classical \cite{Choi:2023znd}
and 1-loop quantum \cite{Kim:2026rnx} levels. 
Also, some results are indirectly inferred 
in the Section 3.2 of \cite{Choi:2023znd}, based on the behaviors of the index. 
The discussions there were based on various assumptions. More precise 
studies on the index will be made in Section 3.

Finally, we note that there is in fact a more universal rule for the lower bound $J_0$.
That is, including the spin quantum numbers carried by the 
graviton $G$ (i.e. not just by $\partial^J$), the lower bound for $J_1+J_2$ is always $2$. 
Although $O_0$ is a very quantum object, rather than 
semiclassical, it would be interesting to better understand how spins 
contribute to stabilize the binary objects together with the orbital 
angular momentum.

\subsection{Binary black holes}

In this section, we study the product cohomologies of 
the form (\ref{product-general}) with both $O_1$ and $O_2$ taken to be 
the black hole type (fortuitous) cohomology $O_0$ of (\ref{core}). 
The simplest possible product at $J=0$ yields a trivial cohomology, 
$(O_0)^2=0$, by Fermi statistics. We would like to see which of 
$O_0 \partial^J O_0$ represent nontrivial cohomologies when $J>0$. 
Again, one might have started from more general product cohomologies 
$O_0 \partial_{\dot+}^{a} \partial_{\dot-}^{b} O_0$
with both types of derivatives, but the $SU(2)_r$ raising operator 
transforms them to the highest weight state (\ref{product-general}).

Like the previous subsection, we only need to study whether the product is $Q$-exact. 
It suffices to check $Q_0$-exactness. This is because the image of $Q_n$ for $n>0$ always
contains $n$ pairs of ($\dot+,\dot-$) indices, which the operator
$O_0~\partial_{\dot+}^{J} O_0$ does not have.

We find that $O_0~\partial_{\dot+}^{J} O_0$ is exactly zero when $J\leq2$. 
For $3\leq J\leq 6$, we find they are $Q_0$-exact, $O_0\partial^J O_0=Q_0 U_J$. 
To find $U_J$'s, we first use the `mod-$p$' method of \cite{Kim:2026rnx} 
to find the possible forms of $U_J$. For instance, we find 
\begin{align}
    U_3=&\frac{45i}{2}\, \epsilon^{ilq}\epsilon^{jnp}\epsilon^{kmr} \partial_{\dot+}(\Tr(\phi^s\psi_i))\, \partial_{\dot+}(\Tr(\phi^t\psi_j) )\Tr(\psi_k\psi_l)\, \Tr(\psi_m\psi_n)\, \partial_{\dot+}(\Tr(\psi_p\psi_s))\, \Tr(\psi_q\psi_t\psi_r)\nonumber \\ 
    &-\frac{35i}{8}\, \epsilon^{imn}\epsilon^{jlr}\epsilon^{kpq} \partial_{\dot+}(\Tr(\phi^s\psi_s))\, \partial_{\dot+}(\Tr(\phi^t\psi_i) )\Tr(\psi_j\psi_k)\, \Tr(\psi_l\psi_m)\, \Tr(\psi_n\psi_p)\, \partial_{\dot+}(\Tr(\psi_q\psi_t\psi_r))
\end{align}
and $U_4=2\partial_{\dot+}U_3$. 
We also have explicit expressions for $U_J$ at $J=5,6$, 
which are rather cumbersome.  We shall not report their forms here.\footnote{The 
complete sets of $Q_0$-exact bases are very large at the charge sectors of $J=5,6$. 
We used a subset of bases, restricting the number of $f$ letters, and managed 
to find $U_5$, $U_6$.}

For $J\geq7$, we now argue that it is not $Q_0$-exact. 
We act $\bar{S}^{m\dot+}$, $Q^m_+$ on it and check that it is not $Q_0$-exact, 
which proves that $O_0 \partial^J O_0$ is not either. For all $J\geq3$, one obtains 
\begin{align}\label{Q3S3}
    \left(\prod_{n=1}^3 Q^n_+\bar S^{n\dot+}\right)(O_0 ~ \partial_{\dot+}^J O_0)\ 
    = 6400 J(J-1)(J-2) P ~ \partial_{\dot+}^{J-3} P\ ,
\end{align}
where $P$ is a descendant of $O_0$, defined in (\ref{O0-w-desc}).
$P$ contains terms with six $\psi$'s and one $f$. 
Hence $P~\partial_{\dot+}^{J-3}P$ contains terms with 
$12$ $\psi$'s, 
$2$ $f$'s and $J-3$ covariant derivatives $D_{\dot{+}}$ acting on them. 
Since these terms do not carry any $\phi$ or $\lambda_{\dot\alpha}$, 
they cannot be images of $Q_0$.
So $O_0~\partial_{\dot+}^JO_0$ is not $Q_0$-exact if these 
obstructing terms do not vanish or cancel.
When $J$ is too small, these terms vanish by Fermi statistics. 
To see this, note that for $SU(2)$, $\psi$ without derivatives has only 
$9$ independent components. So at least $3$ of the $12$ $\psi$'s must carry a derivative in order for such terms not to vanish. Since we have $J-3$ derivatives in these terms, 
one requires $J-3\geq3$. This leads to 
$J\geq 6$. Moreover, for $J=6$, one can show that various terms 
of this form completely cancel.
To see this, note that 
\begin{align}
    P~\partial_{\dot+}^{3}P = \partial_{\dot+} \left(P~ (\partial_{\dot+}^2P) - \frac{1}{2} (\partial_{\dot+}P)~(\partial_{\dot+} P) \right) 
    \stackrel{\psi^{12}f^2}{\longrightarrow} 0\ .
\end{align}
The expression inside the parenthesis has $12$ $\psi$'s acted by only two derivatives, 
so has $10$ $\psi$'s whose multiplication vanishes by Fermi statistics.
The smallest $J$ at which the obstruction terms do not 
cancel is therefore $J=7$. In fact,  
we found that such $\psi^{12} f^2$ terms never vanish at all  $J\geq7$
as follows. For instance, expanding 
$P~\partial_{\dot+}^{J-3}P$ in terms of the matrix elements, 
we find that for all $J=7,\cdots, 33$, there is a nonzero term
\begin{eqnarray}\label{nonvanish}
     &&-\frac{3}{16}(J-3)(J-4)(J-5) (\psi_1^1\psi_1^2\psi_1^3\psi_2^1\psi_2^2\psi_2^3\psi_3^1\psi_3^2
     \psi_3^3) (D_{\dot+}\psi_1^1)(D_{\dot+}\psi_2^1)(D_{\dot+}\psi_3^1)
     \nonumber\\
     &&\hspace{5cm}\cdot
     \left(f^{2}(D_{\dot+}^{J-6}f^{3})-f^{3}(D_{\dot+}^{J-6}f^{2})\right)\in P~\partial_{\dot+}^{J-3}P
\end{eqnarray}
where the superscripts are the adjoint $SU(2)$ color 
indices and the subscripts are the  $SU(3)$ indices. 
(We use the convention $\psi_m=\frac{1}{2}\psi_m^a \sigma^a$, $f=\frac{1}{2}f^a \sigma^a$ where $\sigma^a$ are the Pauli matrices.)
Note that this term vanishes for $J=6$, due to the 
expression in parentheses on the second line.
It is also possible to analytically argue that terms like (\ref{nonvanish})  
never cancel for $J\geq7$. Consider the terms of $\partial_{\dot+}^{J-3}P$ in which $J-6$ of the derivatives all act on $f$ and the remaining three act on $3$ of the $6$ 
$\psi$'s. By the Leibniz rule there are $\binom{J-3}{J-6}=\binom{J-3}{3}$ ways to choose the derivatives acting on $f$, while the distribution of the other three over the $\psi$'s does not depend on $J$. Then in $P\partial^{J-3}P$, 
such a term would have a coefficient given by $\binom{J-3}{3}$ times the same 
number as the $J=7$ case, with $D_{\dot+}f$ replaced by $D_{\dot+}^{J-6}f$. Since the expression is non-zero at $J=7$, it is non-zero for every $J\geq 7$, with coefficient $-\frac{3}{16}(J-3)(J-4)(J-5)\propto \binom{J-3}{3}$.

One can also argue that $O_0 ~ \partial^J O_0$ for $J\geq 7$ 
are not cohomologous to multi-gravitons. Again recall that 
$P~\partial_{\dot+}^{J-3}P$ contains terms of the form $\psi^{12}f^2$. 
In our representatives of graviton cohomologies, terms containing 
$f$ should also carry a scalar $\phi^m$ (for $w^m={\rm Tr}(\phi^mf+\cdots)$) or 
$\lambda_{\dot\alpha}$ (for ${\rm Tr}(\lambda_{\dot\alpha}f+\cdots)$), 
which is not the case for the term above. Moreover, a term containing $f$ but no $\phi^m$ and $\lambda_{\dot\alpha}$ cannot be generated by adding $Q_0$-exact terms either. 
Therefore, these terms obstruct $O_0~\partial^J O_0$ from being $Q_0$-cohomologous 
to gravitons. $O_0\partial^J O_0$ cannot be quantum $Q$-cohomologous to gravitons at higher $\ell$-loop level, because $Q_n$ at $n>0$ cannot produce this operator 
which do not carry $\dot\alpha=\dot{-}$ indices.

\section{Revisiting the index}

The dressed cohomologies of Section 2.1 can shed more lights on 
the $SU(2)$ cohomologies, combined with 
the  studies on the index. \cite{Choi:2023znd} studied the index 
of the $SU(2)$ theory, subtracting the contributions from multi-gravitons 
until certain order in fugacity.\footnote{\cite{Choi:2023znd} counted 
graviton cohomologies by restricting the letters to diagonal matrices, 
which was later shown in some theories to miss `non-Coulombic' multi-gravitons 
\cite{Chang:2025mqp,Choi:2025bhi,Choi:2026faq,Kim:2026mch,Kibe:2026qid,Kibe:2026gsg}. 
We honestly re-counted the $SU(2)$ gravitons till $t^{39}$ order,  finding the same
results as \cite{Choi:2023znd}.} The subtracted $SU(2)$ index is given by
\begin{eqnarray}\label{fortuity_index}
    Z-Z_{\rm grav}&=&\Big[-t^{24}-\chi_{(1,3)}t^{32} -\left(\chi_{(1,\bar{3})}+\chi_{(3,6)}\right)t^{34} -\chi_{(2,3)}t^{35} +\left(\chi_{(3,1)}+\chi_{(3,8)}\right)t^{36}\\
    &&\ \ -\left(\chi_{(2,\bar{3})}+\chi_{(4,6)}\right)t^{37} +\chi_{(5,3)}t^{38} +\left(\chi_{(2,1)}+2\chi_{(4,1)}+\chi_{(4,8)}\right)t^{39}
    +\mathcal{O}(t^{40})\Big] \chi_D\ ,\nonumber
\end{eqnarray}
where the exponents of $t$ are the charge 
$j=2(R_1+R_2+R_3)+3(J_1+J_2)$, and $\chi_{(2j_r+1,R)}$ is the 
character of spin $j_r$ representation of $SU(2)_r$ and representation $R$ of $SU(3)$. 
$\chi_D$ is the character of a supermultiplet $A_1\overline{L}$ 
\cite{Choi:2023znd}, 
accounting for contributions from the $PSU(1,2|3)$ descendants. 
In other words, the expression inside the square bracket represents the contributions 
from the primary non-graviton cohomologies. Strictly speaking, there might 
in principle appear non-graviton cohomologies not of the $A_1\overline{L}$ type 
at certain order, accompanied by different characters than $\chi_D$. 
However, through the order studied in this section, it will be iteratively justified 
that only the $A_1\overline{L}$ multiplets appear.

\cite{Choi:2023znd} attempted 
to interpret various terms in the range $24\leq j\leq 40$, 
in terms of the possible dressed cohomologies of (\ref{product-1-type-der}) and 
(\ref{product-1-type-der-2}), with the assumption that no more core black hole 
cohomologies exist apart from $O_0$ and its descendants. We shall revisit this
interpretation with the knowledge of Section 2.1. Start from the lower order terms, 
we will account for them with the cohomologies of Section 2.1. 
We will be able to detect new core cohomologies when those of Section 2.1 
fail to account for the index. 
Note that, at various orders, the pairing-lifting patterns of dressed cohomologies 
will be slightly different from the scenarios speculated in \cite{Choi:2023znd}.

Note that whenever we state the existence/absence of cohomologous relations 
without particular arguments, we have checked them by the mod $p$ method of \cite{Kim:2026rnx}.

\paragraph{ Level $24\leq j \leq 31$:}
The first term $-t^{24}$ of (\ref{fortuity_index}) is interpreted as $O_0$. 
For $24<j\leq 31$, there are no product cohomologies at tree level, which accounts 
for the vanishing index.

\paragraph{Level $j=32$:}
The only dressed cohomology at this order is $O_0~w^m$, accounting for 
the term $-\chi_{(1,3)}t^{32}$ in the index.

\paragraph{Level $j=33$:}
The dressed cohomologies at this order are as follows: 
\begin{align}
    O_0\partial_{\dot\alpha}{v^m}_n\ \ ,\ \ 
    O_0~w_{\dot\alpha}\ .
\end{align}
Also, cohomologies of the form $O_0~G_1G_2$ dressed by two gravitons 
are $Q_0$-exact. The above two cohomologies are in fact 
$Q_0$-cohomologous to the superconformal descendants of $O_0~w^m$:
\begin{eqnarray}
    O_0\,\partial_{\dot\alpha}{v^m}_n 
    &\sim&\frac{2}{5}\left(\bar{Q}_{n\dot\alpha}\left(O_0~w^m\right)-\frac{1}{3}\delta^m_n\,\bar{Q}_{p\dot\alpha}\left(O_0~w^p\right)\right)\ ,\nonumber\\
    O_0w_{\dot\alpha} &\sim& 
    \frac{1}{3}\,\bar{Q}_{m\dot\alpha}\left(O_0~w^m\right)\ ,
\end{eqnarray}
where $\sim$ means $Q_0$-cohomologous.
So among the dressed cohomologies of Section 2.1, 
there are no new primaries at $j=33$, which accounts for 
the vanishing of the $t^{33}$ term in \eqref{fortuity_index}.

\paragraph{Level $j=34$:}
The following dressed cohomologies appear at this order: 
\begin{equation}\label{34-dressed}
    O_0~\partial_{\dot\alpha\vphantom{(\dot\beta)}}\partial_{\dot\beta\vphantom{(\dot\beta)}}u^{mn}
    \ \ ,\ \ 
    O_0~\partial^{\dot\alpha}v_{m\dot\alpha\vphantom{(\dot\beta)}}\ \ ,\ \ 
    O_0~\partial_{(\dot\alpha|\vphantom{(\dot\beta)}}v_{m|\dot\beta)\vphantom{(\dot\beta)}} \,.
\end{equation}
All multiply-dressed cohomologies $O_0~G_1G_2$ are $Q_0$-exact. 
The first two of (\ref{34-dressed})  
are not cohomologous to the descendants at tree level. 
Moreover, since $O_0~\partial_{\dot\alpha}\partial_{\dot\beta}u^{mn}$ does not contain a contracted pair of $(\dot+,\dot-)$ indices, it cannot be cohomologous to descendants at loop orders.
As for $O_0~\partial^{\dot\alpha}v_{m\dot\alpha}$, since it contains one contracted pair of $(\dot+,\dot-)$ indices, it cannot be cohomologous to descendants at two-loop order or beyond. At one-loop, we explicitly checked that it is not. 
However, the last operator of (\ref{34-dressed}) is $Q_0$-cohomologous 
to a descendant of $O_0~w^m$: 
\begin{align}
    O_0~\partial_{(\dot\alpha|\vphantom{\dot\beta)}}v_{m|\dot\beta)\vphantom{(\dot\alpha}}
    \sim -\frac{1}{5}\bar{Q}_{m(\dot\alpha|\vphantom{\dot\beta)}}\bar{Q}_{n|\dot\beta)\vphantom{(\dot\alpha}}\left(O_0~w^n\right).
\end{align}
So collecting all, the first two of (\ref{34-dressed}) 
accounts for the $-\chi_{(3,6)}t^{34}-\chi_{(1,\bar{3})}t^{34}$ terms 
of (\ref{fortuity_index}).

\paragraph{Level $j=35$:}
The following dressed cohomologies appear at this order: 
\begin{equation}\label{35-dressed}
    O_0~\partial_{\dot\alpha\vphantom{(\dot\beta)}}w^m \ \ ,\ \ 
    O_0~\partial_{(\dot\alpha\vphantom{(\dot\beta)}}\partial_{\dot\beta\vphantom{(\dot\beta)}}
    {u^m}_{\dot\gamma)\vphantom{(\dot\beta)}}
    \ \ ,\ \  O_0~\partial_{\dot\alpha\vphantom{(\dot\beta)}}\partial^{\dot\beta}
    {u^m}_{\dot\beta\vphantom{(\dot\beta)}}\,.
\end{equation}
All the multiply-dressed cohomologies $O_0~G_1G_2$ are $Q_0$-exact. The first one
of (\ref{35-dressed}) is not cohomologous to the descendants at tree level. 
Also, since it does not contain a contracted pair of $(\dot+,\dot-)$, it cannot be cohomologous to the descendant at loop orders. 
However, the other two are $Q_0$-cohomologous to the descendants: 
\begin{eqnarray}
O_0~\partial_{(\dot\alpha\vphantom{(\dot\beta)}}\partial_{\dot\beta\vphantom{(\dot\beta)}}{u^m}_{\dot\gamma)\vphantom{(\dot\beta)}}
  &\sim& \frac{2}{5}\bar{Q}_{n(\dot\alpha\vphantom{(\dot\beta)}}
\left(O_0~\partial_{\dot\beta\vphantom{(\dot\beta)}}
\partial_{\dot\gamma)\vphantom{(\dot\beta)}} u^{mn}\right) 
-\frac{1}{75}\epsilon^{npq}\bar{Q}_{n(\dot\alpha|\vphantom{(\dot\beta)}}
\bar{Q}_{p|\dot\beta|\vphantom{(\dot\beta)}}\bar{Q}_{q|\dot\gamma)\vphantom{(\dot\beta)}}
\left(O_0~w^m\right)\ ,\\
    O_0~\partial_{\dot\alpha}\partial^{\dot\beta}{u^m}_{\dot\beta} &\sim & -\frac{1}{7}\bar{Q}_{n}^{\ \dot\beta}\left(O_0~\partial_{\dot\beta}\partial_{\dot\alpha}u^{mn}\right) -\frac{3}{14}\epsilon^{mnp}\bar{Q}_{n\dot\alpha}\left(O_0~\partial^{\dot\beta} v_{p\dot\beta}\right)+\frac{1}{70}\,\epsilon^{mnq}\bar{Q}_{n}^{\ \dot\beta} \bar{Q}_{p\dot\beta}\bar{Q}_{q\dot\alpha}\left(O_0~w^p\right) \,.\nonumber 
\end{eqnarray}
Therefore, the first of (\ref{35-dressed}) accounts for the term 
$-\chi_{(2,3)}t^{35}$ of \eqref{fortuity_index}.

\paragraph{Level $j=36$:}
The following dressed cohomologies appear at this order: 
\begin{equation}\label{36-dressed}
    O_0~\partial_{\dot\alpha\vphantom{(\dot\beta)}}\partial_{\dot\beta\vphantom{(\dot\beta)}}{v^m}_{n\vphantom{(\dot\beta)}}\ ,\ 
    O_0~\partial_{(\dot\alpha\vphantom{(\dot\beta)}}w_{\dot\beta)\vphantom{(\dot\beta)}}\ ,\ 
    O_0~\partial^{\dot\alpha}w_{\dot\alpha\vphantom{(\dot\beta)}}\ ,\ 
    O_0~\partial_{\dot\alpha\vphantom{(\dot\beta)}}\partial_{\dot\beta\vphantom{(\dot\beta)}}u\ .
\end{equation}
All the multiply-dressed cohomologies of the form $O_0~G_1G_2$ or $O_0~G_1G_2G_3$ are 
$Q_0$-exact. The first two of (\ref{36-dressed}) are not cohomologous to the  
descendants at tree level. As they do not contain a contracted pair of $(\dot+,\dot-)$, they cannot be cohomologous to the descendants at loop orders either. 
They already account for the 
terms $\left(\chi_{(3,8)}+\chi_{(3,1)}\right)t^{36}$ of (\ref{fortuity_index}). 
In the next paragraph, we shall explain why the last two of (\ref{36-dressed}) 
are not primary cohomologies.

The third of (\ref{36-dressed}) is not $Q_0$-cohomologous 
to the descendants. However, it is 1-loop cohomologous to a linear combination of them, 
\begin{equation}\label{Q1O1}
    Q_1 O_1 \sim  
    42O_0~\partial^{\dot\alpha}w_{\dot\alpha} 
    -\frac{3}{5}Q^m\bar{Q}_m^{~\dot\alpha}\bar{Q}_{n\dot\alpha}\left(O_0~w^n\right) +12\bar{Q}_m^{~\dot\alpha}\left(O_0~\partial_{\dot\alpha}w^m\right) 
    -6Q^m\left(O_0~\partial^{\dot\alpha}v_{m\dot\alpha}\right)\ , 
\end{equation}
where $O_1$ is a classical core fortuitous cohomology found in \cite{Choi:2023znd}. 
$O_1$ is a classical cohomology which was shown to lift at 1-loop level in \cite{Kim:2026rnx}, and one can rephrase its result as (\ref{Q1O1}). 
Regarding $O_1=\Lambda_0$ and replacing $\sim$ by adding $Q_0\Lambda_1$, 
the left hand side takes the form of $Q_1\Lambda_0+Q_0\Lambda_1$ 
with $Q_0\Lambda_0=0$, which are the 1-loop $Q$-exactness conditions 
(\ref{exact-leading}), (\ref{lower-Lambda}) for the right hand side of (\ref{Q1O1}).
The last operator of (\ref{36-dressed}) 
is $Q_0$-cohomologous to the descendants:
\begin{eqnarray}
  O_0~\partial_{\dot\alpha}\partial_{\dot\beta}u&\sim &
  \frac{4}{35}\bar{Q}_{p}^{\ \dot\gamma}\bar{Q}_{q\dot\gamma}\left(O_0~\partial_{\dot\alpha}\partial_{\dot\beta}
    u^{pq}\right) -\frac{1}{7}\epsilon^{mpq}\bar{Q}_{p\dot\alpha}\bar{Q}_{q\dot\beta}\left(O_0~\partial^{\dot\gamma}v_{m\dot\gamma}\right)\nonumber\\
    &&+\frac{1}{50}\,\epsilon^{pqr}\bar{Q}_{p\dot\alpha}\bar{Q}_{q\dot\beta}\bar{Q}_{r\dot\gamma}\bar{Q}_{m}^{\ \dot\gamma}\left(O_0~w^m\right)\,.
\end{eqnarray}

\paragraph{Level $j=37$:}
The following dressed cohomologies appear at this order:
\begin{equation}\label{37-dressed}
    O_0~\partial_{\dot\alpha\vphantom{(\dot\beta)}}\partial_{\dot\beta\vphantom{(\dot\beta)}}\partial_{\dot\gamma\vphantom{(\dot\beta)}}u^{mn} \ \ ,\ \ 
    O_0~\partial_{\dot\alpha\vphantom{(\dot\beta)}}\partial^{\dot\beta} v_{m\dot\beta\vphantom{(\dot\beta)}}\ \ ,\ \ O_0~\partial_{(\dot\alpha\vphantom{(\dot\beta)}}
    \partial_{\dot\beta|\vphantom{(\dot\beta)}} 
    v_{m|\dot\gamma)\vphantom{(\dot\beta)}}\ .
\end{equation}
All multiply-dressed cohomologies $O_0~G_1G_2$, $O_0~G_1G_2G_3$ are $Q_0$-exact. 
The first two of (\ref{37-dressed}) are not cohomologous to any descendants at tree level.
Furthermore, since
$O_0~\partial_{\dot\alpha}\partial_{\dot\beta}\partial_{\dot\gamma}u^{mn}$ does not 
contain a contracted pair of $(\dot+,\dot-)$, it cannot be cohomologous to descendants 
at loop levels. For the similar reason, 
$O_0~\partial_{\dot\alpha}\partial^{\dot\beta}v_{m\dot\beta}$ 
cannot be cohomologous to descendants 
at higher than 1-loop order. At 1-loop, we explicitly checked that it is not. 
However, the last one is $Q_0$-cohomologous to descendants:
\begin{equation}
O_0~\partial_{(\dot\alpha\vphantom{(\dot\beta)}}
\partial_{\dot\beta|\vphantom{(\dot\beta)}}
    v_{m|\dot\gamma)\vphantom{(\dot\beta)}}\sim 
    \frac{1}{2}\bar{Q}_{n(\dot\alpha\vphantom{(\dot\beta)}}
\left(O_0~\partial_{\dot\beta\vphantom{(\dot\beta)}}
\partial_{\dot\gamma)\vphantom{(\dot\beta)}}{v^n}_{m\vphantom{(\dot\beta)}}\right)
    +\frac{2}{7}\bar{Q}_{m(\dot\alpha|\vphantom{(\dot\beta)}}
    \bar{Q}_{n|\dot\beta\vphantom{(\dot\beta)}}
    \left(O_0~\partial_{\dot\gamma)\vphantom{(\dot\beta)}}w^n\right)
    -\frac{4}{7}\bar{Q}_{m(\dot\alpha\vphantom{(\dot\beta)}}\left(O_0~\partial_{\dot\beta\vphantom{(\dot\beta)}}
     w_{\dot\gamma)\vphantom{(\dot\beta)}}\right)\ .
\end{equation}
So the first two of (\ref{37-dressed}) account for the
$-\chi_{(4,6)}t^{37}-\chi_{(2,\bar{3})}t^{37}$ terms of (\ref{fortuity_index}).

\paragraph{Level $j=38$:}
The following dressed cohomologies appear at this order:
\begin{equation}\label{38-dressed}
    O_0~\partial_{\dot\alpha\vphantom{(\dot\beta)}}\partial_{\dot\beta\vphantom{(\dot\beta)}}w^m \ \ ,\ \ 
    O_0~\partial_{(\dot\alpha\vphantom{(\dot\beta)}}\partial_{\dot\beta\vphantom{(\dot\beta)}}\partial_{\dot\gamma\vphantom{(\dot\beta)}}{u^m}_{\dot\delta)\vphantom{(\dot\beta)}} 
    \ \ ,\ \ 
    O_0~\partial_{\dot\alpha\vphantom{(\dot\beta)}}\partial_{\dot\beta\vphantom{(\dot\beta)}}\partial^{\dot\gamma}
    {u^m}_{\dot\gamma\vphantom{(\dot\beta)}}\ .
\end{equation}
All multiply-dressed cohomologies are $Q_0$-exact. 
(\ref{38-dressed}) are all not $Q_0$-cohomologous to the descendants. 
At loop orders, the first two of (\ref{38-dressed})
do not contain a contracted pair of $(\dot+,\dot-)$ so they cannot be cohomologous 
to descendants. For the same reason, the third of (\ref{38-dressed}) 
cannot be cohomologous to descendants at higher than 1-loop order. 
At 1-loop, we checked that it is not.  
So all of (\ref{38-dressed}) are new primaries at $j=38$. 
The contributions from the first and the last ones cancel in the index, 
accounting for the term $+\chi_{(5,3)}t^{38}$ of \eqref{fortuity_index}.

\paragraph{Level $j=39$:}
The following dressed cohomologies appear at this order:
\begin{equation}\label{39-dressed}
    O_0~\partial_{(\dot\alpha\vphantom{(\dot\beta)}}\partial_{\dot\beta\vphantom{(\dot\beta)}}\partial_{\dot\gamma)\vphantom{(\dot\beta)}}{v^m}_{n\vphantom{(\dot\beta)}}
    \ ,\ 
    O_0~\partial_{(\dot\alpha\vphantom{(\dot\beta)}}\partial_{\dot\beta\vphantom{(\dot\beta)}}w_{\dot\gamma)\vphantom{(\dot\beta)}}
    \ ,\ O_0~\partial_{\dot\alpha\vphantom{(\dot\beta)}}\partial^{\dot\beta}w_{\dot\beta\vphantom{(\dot\beta)}}
    \ ,\ O_0~\partial_{(\dot\alpha\vphantom{(\dot\beta)}}\partial_{\dot\beta\vphantom{(\dot\beta)}}\partial_{\dot\gamma)\vphantom{(\dot\beta)}}u\ .
\end{equation}
All multiply-dressed cohomologies are $Q_0$-exact. The first three 
are not cohomologous to the descendants at tree level. 
Since the first two do not contain a contracted pair of $(\dot+,\dot-)$, they cannot be cohomologous to the descendants at loop orders. 
For the same reason, the third of (\ref{39-dressed}) cannot be cohomologous to descendants
at higher than 1-loop order. At one-loop order, we checked that it is not.
However, the last one is 
$Q_0$-cohomologous to descendants: 
\begin{eqnarray}
O_0~\partial_{(\dot\alpha\vphantom{(\dot\beta)}}\partial_{\dot\beta\vphantom{(\dot\beta)}}\partial_{\dot\gamma)\vphantom{(\dot\beta)}} u 
    &\sim & 
    \bar Q_{m(\dot\alpha\vphantom{(\dot\beta)}}\left(O_0~\partial_{\dot\beta\vphantom{(\dot\beta)}}\partial_{\dot\gamma)\vphantom{(\dot\beta)}} \partial^{\dot\delta} {u^m}_{\dot\delta\vphantom{(\dot\beta)}}\right) +\frac{2}{3}\bar Q_{m\vphantom{(\dot\beta)}}^{\ \dot\delta} \left(O_0~\partial_{(\dot\alpha\vphantom{(\dot\beta)}}\partial_{\dot\beta\vphantom{(\dot\beta)}}\partial_{\dot\gamma)\vphantom{(\dot\beta)}} 
    {u^m}_{\dot\delta\vphantom{(\dot\beta)}}\right) +\frac{1}{3}\bar Q_{m(\dot\alpha|\vphantom{(\dot\beta)}}\bar Q_{n\vphantom{(\dot\beta)}}^{\ \dot\delta} \left(O_0~\partial_{|\dot\beta\vphantom{(\dot\beta)}}\partial_{\dot\gamma)\vphantom{(\dot\beta)}}\partial_{\dot\delta\vphantom{(\dot\beta)}} u^{mn}\right) \nonumber\\
    &&+\frac{1}{6}\epsilon^{mnp}\bar Q_{m(\dot\alpha|\vphantom{(\dot\beta)}}\bar Q_{n|\dot\beta\vphantom{(\dot\beta)}} \left(O_0~\partial_{\dot\gamma)\vphantom{(\dot\beta)}}\partial^{\dot\delta} v_{p\dot\delta\vphantom{(\dot\beta)}}\right) +\frac{1}{12}\epsilon^{mnp}\bar Q_{m(\dot\alpha|\vphantom{(\dot\beta)}}\bar Q_{n\vphantom{(\dot\beta)}}^{\ \dot\delta} \left(O_0~\partial_{|\dot\beta\vphantom{(\dot\beta)}}\partial_{\dot\gamma)\vphantom{(\dot\beta)}} v_{p\dot\delta\vphantom{(\dot\beta)}}\right)\nonumber\\
    &&+\frac{1}{36}\epsilon^{mnp}\bar Q_{m(\dot\alpha|\vphantom{(\dot\beta)}}\bar Q_{n|\dot\beta|\vphantom{(\dot\beta)}} \bar Q_{p|\dot\gamma)\vphantom{(\dot\beta)}}\left(O_0~\partial^{\dot\delta} w_{\dot\delta\vphantom{(\dot\beta)}}\right) +\frac{1}{16}\epsilon^{mnp}\bar Q_{m(\dot\alpha|\vphantom{(\dot\beta)}}\bar Q_{n|\dot\beta|\vphantom{(\dot\beta)}}\bar Q_{q\vphantom{(\dot\beta)}}^{\ \dot\delta}\left(O_0~\partial_{|\dot\gamma)\vphantom{(\dot\beta)}}\partial_{\dot\delta\vphantom{(\dot\beta)}} 
    {v^q}_{p\vphantom{(\dot\beta)}}\right).
\end{eqnarray}
So the first three of (\ref{39-dressed}) contribute the terms $\left(\chi_{(4,8)}+\chi_{(4,1)}+\chi_{(2,1)}\right)t^{39}$ to the index, 
which only partly accounts for the terms $\left(\chi_{(2,1)}+2\chi_{(4,1)}+\chi_{(4,8)}\right)t^{39}$ 
of (\ref{fortuity_index}).

The dressed cohomologies (\ref{39-dressed}) of Section 2.1 cannot account for 
the extra $+\chi_{(4,1)}t^{39}$ term of the index. 
Therefore, there should be one set of new bosonic cohomologies in $(4,1)$, 
which could be a new core cohomology. \cite{Li:2026eub} recently 
reported new cohomologies at these quantum numbers.
It will be interesting to explicitly construct a suggestive representative of this 
new `core' cohomology and study its internal structures.

\vskip 0.5cm

\hspace*{-0.8cm} {\bf\large Acknowledgements}
\vskip 0.2cm

\hspace*{-0.75cm} This work is supported in part by the NRF grant RS-2026-25477643. 
We thank Jehyun Lee and Siyul Lee for helpful discussions.

\end{document}